\documentclass[conference]{IEEEtran}
\IEEEoverridecommandlockouts
\usepackage{eso-pic}
\AddToShipoutPictureBG*{%
  \AtPageLowerLeft{%
    \put(\LenToUnit{0.5\paperwidth},\LenToUnit{0.45in}){%
      \makebox(0,0){\parbox{0.85\textwidth}{\centering\footnotesize
        This work has been submitted to the IEEE for possible publication. Copyright may be transferred without notice, after which this version may no longer be accessible.}}%
    }%
  }%
}
\usepackage{cite}
\usepackage{amsmath,amssymb,amsfonts}
\usepackage{algorithmic}
\usepackage{graphicx}
\usepackage{booktabs}
\usepackage{tabularx}
\usepackage{array}
\usepackage{balance}
\usepackage{multirow}
\usepackage{microtype}

\newcolumntype{Y}{>{\raggedright\arraybackslash}X}
\usepackage{textcomp}
\usepackage{xcolor}
\usepackage{tikz}
\usepackage{color,soul}
\usepackage{float}
\usetikzlibrary{arrows.meta,positioning,fit,calc,shapes.multipart,backgrounds,decorations.pathreplacing}

\definecolor{physblue}{RGB}{0,103,172}
\definecolor{learngold}{RGB}{224,142,0}
\definecolor{pilotgreen}{RGB}{0,145,95}
\definecolor{pilotblue}{RGB}{0,100,170}
\definecolor{inputteal}{RGB}{0,132,137}
\definecolor{midgray}{RGB}{100,100,100}

\def\BibTeX{{\rm B\kern-.05em{\sc i\kern-.025em b}\kern-.08em
    T\kern-.1667em\lower.7ex\hbox{E}\kern-.125emX}}
\begin{document}

\title{Collision-Aware Grant-Free Near-Field Localization with Reconfigurable Intelligent Surfaces}

\author{
\IEEEauthorblockN{
Tahmid Zaman Tahi\IEEEauthorrefmark{1},
Syed Samiul Alam \IEEEauthorrefmark{1},
Haolin Tang\IEEEauthorrefmark{2},
Changqing Luo\IEEEauthorrefmark{3},
Wei Wang\IEEEauthorrefmark{4},
and Yanxiao Zhao\IEEEauthorrefmark{1}
%and Min Song\IEEEauthorrefmark{5}
}
\IEEEauthorblockA{
\IEEEauthorrefmark{1}Dept. of Electrical \& Computer Eng., Virginia Commonwealth University, USA,
\{tahit, alams10, yzhao7\}@vcu.edu\\
\IEEEauthorrefmark{2}School of Engineering and Computing, Fairfield University, USA,
htang@fairfield.edu\\
\IEEEauthorrefmark{3}Dept. of Information Science Technology, University of Houston, USA, cluo3@central.uh.edu\\
\IEEEauthorrefmark{4}Dept. of Computer Science, San Diego State University, USA, wwang@sdsu.edu\\
%\IEEEauthorrefmark{5}Dept. of Electrical and Computer Engineering, Stevens Institute of Technology, USA, msong6@stevens.edu
}
}

\maketitle
\flushbottom
\begin{abstract}
Near-field localization with reconfigurable intelligent surfaces
(RISs) offers a promising approach to high-precision three-dimensional
(3-D) positioning. However, existing approaches often assume known
user counts, perfect channel knowledge, or collision-free pilots.
These assumptions are difficult to satisfy in practical grant-free
networks. In particular, when several users select the same pilot, stronger signals
can mask weaker users, making both user counting and localization
difficult. To tackle this challenge, we propose Residual Source-Set Estimation (RSSE), a hybrid
framework that recovers complete user sets directly from superimposed
signals without a known user count or prior signal separation.
RSSE exploits near-field wavefront curvature and diverse RIS states,
combining pre-cancellation refinement with iterative residual search
to unmask weaker same-pilot users and identify candidate locations. Since several candidates may correspond to one user, a
pilot-aware Transformer jointly compares and ranks them while
estimating how many users share each pilot. Joint selection uses the estimated base-station--RIS channel to
evaluate candidate sets against the received measurements, combining
candidate-selection and signal-consistency scores before refining
the selected locations.
On 20,000 simulated scenes with up to three synchronized users,
RSSE recovers complete user sets within the prescribed tolerances
in 93.9\% of cases using 64 RIS states and 64 tones, compared with
67.8\% for Group-FISTA.
\par
\end{abstract}
\begin{IEEEkeywords}
near-field localization, reconfigurable intelligent surfaces, grant-free
access, pilot collisions, source-set estimation, user counting
\par
\end{IEEEkeywords}

\section{Introduction}
\label{sec:introduction}

Grant-free access supports low-latency, massive connectivity by allowing
users to transmit without a separate scheduling exchange
\cite{liuyu2018massiveconnectivity}. This reduces control overhead for
intermittently active devices. However, when users select pilots
independently, multiple users may choose the same sequence. Their signals
remain superimposed after pilot processing, and the resulting
multi-user interference can mask weaker users and degrade
three-dimensional (3-D) positioning accuracy. The receiver must
therefore determine both how many users share each pilot and where
they are located.

A reconfigurable intelligent surface (RIS) is a powerful enabler of
grant-free localization. Its reconfigurable aperture provides
rich spatial diversity for user separation. In the radiative near
field, spherical-wave propagation embeds both range and angular
information into location-specific channel signatures
\cite{luzeng2022xlarray,pan2023risnearfield}. By changing the RIS state,
a base station (BS) obtains multiple observations of these signatures,
which can help distinguish users that share the same pilot. 

Exploiting spatial signatures requires techniques capable of resolving multiple users from their superimposed signals. Subspace-based and sparse-recovery methods are approaches for this objective. Multiple signal classification (MUSIC)
performs covariance-based estimation, and spatial smoothing extends
its use to coherent sources
\cite{schmidt1986music,shan1985spatialsmoothing}. Newtonized sparse recovery combines detection with iterative
refinement \cite{mamandipoor2016nomp,zhu2019mnomp}. % Grid-based sparse reconstruction has also been used for source localization with an overcomplete spatial dictionary
% \cite{malioutov2005sparse}.
Sparse Bayesian learning has also been used for joint near-field
signal detection and localization \cite{liu2025uampsbl}. RIS-assisted modified MUSIC separates angular
and distance searches, but assumes statistically independent user
signals and perfect BS--RIS channel knowledge
\cite{ramezani2024modifiedmusic}. NF-SubspaceNet and DCD-MUSIC use learned covariance representations
to handle coherent sources and estimate source counts using narrowband
measurements at a uniform linear array \cite{gast2026aisubspace}. Near-field beam focusing has also been studied for multiple users transmitting a common narrowband pilot, assuming a known user count \cite{yang2025beam}. 

While these approaches focus primarily on localization
accuracy given suitable measurements, user separation in
grant-free access also depends critically on pilot processing
and access protocols. NFMR-Net obtains user-specific channel estimates from distinct pilots
before refining locations \cite{shah2026nfmrnet}. The grant-free
activity-detection method in
\cite{liuyu2018massiveconnectivity} identifies active
device signatures and estimates channels, rather than localizing multiple
users sharing one signature. Closest to the present setting,
Mylonopoulos \emph{et al.}~\cite{mylonopoulos2025joint} consider joint
user detection and RIS-assisted localization with initially unknown
users and possible pilot collisions, combining repeated spatial
inspections with pilot assignment to detected users. However, when users retain their selected pilots throughout sounding,
the receiver must count and localize colliding users directly from
their superimposed signals.

Resolving these collisions requires more than locating peaks
in a spatial search. 
% Stronger signals can mask weaker same-pilot
% users, while several peaks may correspond to one physical user.
% The receiver must therefore uncover candidate locations and
% determine which of them represent distinct users. 
Stronger signals can obscure or mask weaker users sharing the same pilot, 
while multiple peaks may arise from a single physical user. The receiver must therefore identify candidate locations and determine which correspond to distinct users.
To address these challenges, we make the following contributions:
\begin{itemize}
    \item We propose Residual Source-Set Estimation (RSSE), a
    hybrid framework for wideband RIS-assisted near-field 3-D
    localization under persistent pilot collisions. RSSE recovers
    complete pilot-labeled user sets directly from superimposed
    signals, without a supplied user count or prior signal
    separation.

    \item We develop a physics-based residual search that refines
    tentative locations before cancellation and searches the
    residual to uncover weaker same-pilot users. Both initial
    and residual candidates are retained for joint location
    selection, so the cancellation sequence does not by itself
    determine the final user set.

    \item We design a pilot-aware Transformer that jointly ranks
    candidate locations and estimates how many users share
    each pilot, rather than directly regressing user coordinates. Joint selection combines its
    candidate-selection scores with a signal-consistency score
    measuring how well candidate user sets explain the received
    measurements using the estimated BS--RIS channel. The selected
    locations are refined while preserving the inferred
    multiplicities.
\end{itemize}

The remainder of the paper is organized as follows. Section~II presents the system model and problem formulation. Section~III describes the proposed RSSE framework. Section~IV details the experimental setup, and Section~V presents the results and discussion. Section~VI concludes the paper.

\section{System Model and Problem Formulation}
\label{sec:system_model}

We consider a RIS-assisted wideband uplink with an
$M$-antenna BS, an $N$-element planar RIS, and an
unknown number of active users $K$, with $0\leq K\leq3$. The BS collects measurements over $L$ RIS states
and $F$ frequency tones. Each user independently selects one of $U$
public pilots and retains it throughout sounding; several users may
select the same pilot. Users are synchronized to the BS, and propagation channels
and user locations are assumed quasi-static over each sounding interval.
User $k$ transmits pilot $u_k$ with unknown complex gain $\alpha_k$
and has location $\boldsymbol q_k=(\phi_k,\theta_k,r_k)$, where
$\phi_k$, $\theta_k$, and $r_k$ denote its azimuth, elevation, and
distance from the RIS center.

Let $\boldsymbol e_n$ denote the position of RIS element $n$ relative
to the RIS center. For $\boldsymbol q=(\phi,\theta,r)$, the user
position is
$\boldsymbol x(\boldsymbol q)
=r[\cos\theta\cos\phi,\cos\theta\sin\phi,\sin\theta]^{\mathsf T}$,
and its distance to element $n$ is
$d_n(\boldsymbol q)=\|\boldsymbol x(\boldsymbol q)-\boldsymbol e_n\|_2$.
At tone $f$, the frequency is $f_c+\nu_f$, where $f_c$ is the carrier
frequency and $\nu_f$ is the tone offset. The unit-norm steering vector is
\begin{equation}
[\boldsymbol a_f(\boldsymbol q)]_n
=\frac{1}{\sqrt N}
\exp\!\left(-j\frac{2\pi(f_c+\nu_f)}{c}d_n(\boldsymbol q)\right),
\label{eq:spherical_response}
\end{equation}
where $c$ is the speed of light. We model the user--RIS link as a
single spherical-wave path with equal element amplitudes; scalar
attenuation and source amplitude are absorbed into $\alpha_k$.
With synchronized users, range information comes from both wavefront
curvature across the RIS and propagation-induced phase variation
across frequency.

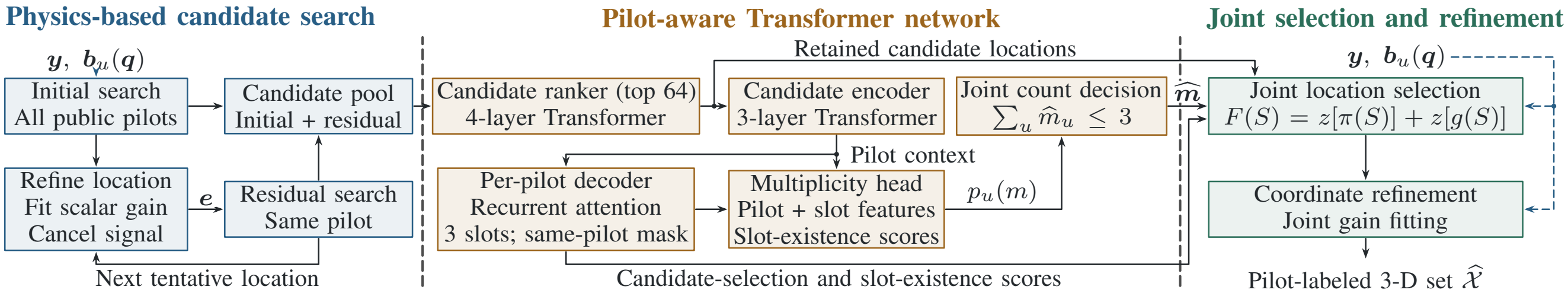
\begin{figure*}[t]
\centering
\begingroup
\definecolor{RSSEphys}{RGB}{40,94,133}
\definecolor{RSSElearn}{RGB}{156,101,29}
\definecolor{RSSEjoint}{RGB}{44,111,90}
\definecolor{RSSEink}{RGB}{35,40,44}
\resizebox{0.96\textwidth}{!}{%
\begin{tikzpicture}[
  x=1cm,y=1cm,
  font=\normalfont\fontfamily{ptm}\fontsize{8}{8.8}\selectfont,
  text=RSSEink,line width=.5pt,line cap=round,line join=round,
  >={Stealth[length=1.2mm,width=.85mm]},
  flow/.style={->,draw=RSSEink,shorten >=.5pt,shorten <=.5pt},
  reuse/.style={flow,draw=RSSEphys,dash pattern=on 2.4pt off 1.5pt},
  block/.style={rectangle,align=center,inner xsep=1.5pt,inner ysep=1.2pt,
    minimum height=.64cm,line width=.5pt,outer sep=0pt},
  phys/.style={block,draw=RSSEphys,fill=RSSEphys!9},
  learned/.style={block,draw=RSSElearn,fill=RSSElearn!10},
  joint/.style={block,draw=RSSEjoint,fill=RSSEjoint!9},
  wire/.style={fill=white,inner xsep=1pt,inner ysep=.5pt,align=center},
  stageboundary/.style={draw=black!70,line width=.8pt,
    dash pattern=on 3.2pt off 1.8pt},
  heading/.style={anchor=west,inner sep=0pt,
    font=\normalfont\fontfamily{ptm}\bfseries\fontsize{9}{10.2}\selectfont}
]

\draw[stageboundary] (4.88,-.34)--(4.88,2.55);
\draw[stageboundary] (13.70,-.34)--(13.70,2.55);

\node[heading,text=RSSEphys] at (.02,2.77) {Physics-based candidate search};
\node[heading,anchor=center,text=RSSElearn] at (9.29,2.77) {Pilot-aware Transformer network};
\node[heading,text=RSSEjoint] at (14.00,2.77) {Joint selection and refinement};

\node[phys,text width=2.02cm] (initial) at (1.08,1.75)
  {Initial search\\All public pilots};
\node[phys,text width=2.08cm] (pool) at (3.67,1.75)
  {Candidate pool\\Initial + residual};
\node[phys,text width=2.02cm] (cancel) at (1.08,.55)
  {Refine location\\Fit scalar gain\\Cancel signal};
\node[phys,text width=2.08cm] (residual) at (3.67,.55)
  {Residual search\\Same pilot};
\node[wire] (inputleft) at (1.08,2.28)
  {$\boldsymbol y,\ \boldsymbol b_u(\boldsymbol q)$};
\draw[reuse] (inputleft.south)--(initial.north);
\draw[flow] (initial.east)--(pool.west);
\draw[flow] (initial.south)--(cancel.north);
\draw[flow] (cancel.east)--node[wire,above=.5pt]{$\boldsymbol e$}(residual.west);
\draw[flow] (residual.north)--(pool.south);
\draw[flow] (residual.south)--(3.67,-.09)--(1.08,-.09)--(cancel.south);
\node[wire,anchor=north] at (2.375,-.12) {Next tentative location};

\node[learned,text width=3.00cm] (ranker) at (6.55,1.75)
  {Candidate ranker (top 64)\\4-layer Transformer};
\node[learned,text width=2.40cm] (encoder) at (9.70,1.75)
  {Candidate encoder\\3-layer Transformer};
\node[learned,text width=2.88cm] (decoder) at (6.55,.55)
  {Per-pilot decoder\\Recurrent attention\\3 slots; same-pilot mask};
\node[learned,text width=2.40cm] (counthead) at (9.70,.55)
  {Multiplicity head\\Pilot + slot features\\Slot-existence scores};
\node[learned,text width=2.34cm] (countdecision) at (12.32,1.75)
  {Joint count decision\\$\sum_u\widehat m_u\leq3$};
\draw[flow] (pool.east)--(ranker.west);
\draw[flow] (ranker.east)--(encoder.west);
\coordinate (retained) at (8.275,1.75);
\fill[RSSEink] (retained) circle (.8pt);
\coordinate (encodedbranch) at (9.70,1.19);
\draw[flow] (encoder.south)--(encodedbranch)--(6.55,1.19)--(decoder.north);
\draw[flow] (encodedbranch)--(counthead.north);
\fill[RSSEink] (encodedbranch) circle (.8pt);
\node[wire,anchor=west] at (9.82,1.19) {Pilot context};
\draw[flow] (decoder.east)--(counthead.west);
\draw[flow] (counthead.east)--node[wire,above=1pt]{$p_u(m)$}(12.32,.55)--(countdecision.south);

% (c) Joint selection, then coordinate refinement.
\node[joint,text width=3.55cm] (selection) at (15.86,1.75)
  {Joint location selection\\$F(S)=z[\pi(S)]+z[g(S)]$};
\node[joint,text width=3.55cm] (refinement) at (15.86,.55)
  {Coordinate refinement\\Joint gain fitting};
\draw[flow] (selection.south)--(refinement.north);
\draw[flow] (refinement.south)--(15.86,-.04);
\node[anchor=north,inner sep=1pt] at (15.86,-.05)
  {Pilot-labeled 3-D set $\widehat{\mathcal X}$};

\draw[flow] (retained)--(8.275,2.28)--(14.57,2.28)--(selection.north -| {14.57,0});
\node[wire,above=.5pt] at (10.85,2.28) {Retained candidate locations};

\draw[flow] (decoder.south)--(6.55,-.09)--(13.80,-.09)--(13.80,1.60)
  --(selection.west |- {0,1.60});
\node[wire,anchor=north] at (9.73,-.12)
  {Candidate-selection and slot-existence scores};
\draw[flow] (countdecision.east)--node[wire,above=1pt]{$\widehat{\boldsymbol m}$}(selection.west);

\node[wire] (inputright) at (16.22,2.32)
  {$\boldsymbol y,\ \boldsymbol b_u(\boldsymbol q)$};
\draw[reuse] (inputright.east)--(18.05,2.32)--(18.05,1.75)--(selection.east);
\draw[reuse] (18.05,1.75)--(18.05,.55)--(refinement.east);
\fill[RSSEphys] (18.05,1.75) circle (.8pt);
\end{tikzpicture}%
}
\endgroup
\caption{RSSE architecture for shared-pilot localization. Dashed arrows supply $\boldsymbol y$ and $\boldsymbol b_u(\boldsymbol q)$.}
\label{fig:overview}
\vspace{-5mm}
\end{figure*}

During localization, the RIS applies known phase vectors
$\{\boldsymbol c_l\}_{l=1}^{L}$ with unit-magnitude entries. Let
$p_{u,l,f}$ be the known unit-modulus symbol of pilot $u$ at RIS state
$l$ and tone $f$. Assuming that the direct user--BS path is blocked
or sufficiently suppressed, the received signal at the BS is:
\begin{equation}
\boldsymbol y_{l,f}
=\sum_{k=1}^{K}\alpha_k p_{u_k,l,f}
\boldsymbol H_f\operatorname{diag}(\boldsymbol c_l)
\boldsymbol a_f(\boldsymbol q_k)+\boldsymbol n_{l,f},
\label{eq:rx_model}
\end{equation}
where $\boldsymbol H_f\in\mathbb C^{M\times N}$ is the BS--RIS
channel matrix and
$\boldsymbol n_{l,f}\sim\mathcal{CN}(\boldsymbol 0,\sigma^2\boldsymbol I_M)$
is noise. The BS spatial response varies with the RIS state, even for a fixed user location.

Separate pilot calibration yields the least-squares (LS) channel
estimate $\widehat{\boldsymbol H}_f$. For a unit-gain source at $\boldsymbol q$ transmitting pilot $u$,
the predicted response is $\boldsymbol b_{l,f,u}(\boldsymbol q)
=p_{u,l,f}\widehat{\boldsymbol H}_f
\operatorname{diag}(\boldsymbol c_l)\boldsymbol a_f(\boldsymbol q)$. Stacking \(\boldsymbol b_{l,f,u}(\boldsymbol q)\) over RIS states, tones, and BS antennas gives \(\boldsymbol b_u(\boldsymbol q)\). The stacked received signal can then be written as
\begin{equation}
\boldsymbol y
=\sum_{k=1}^{K}\alpha_k\boldsymbol b_{u_k}(\boldsymbol q_k)
+\boldsymbol\eta,
\label{eq:stacked_model}
\end{equation}
where $\boldsymbol\eta$ includes receiver noise and the response
error caused by using $\widehat{\boldsymbol H}_f$ in place of
$\boldsymbol H_f$.

Let $m_u=\sum_{k=1}^{K}\mathbf{1}\{u_k=u\}$ denote the number
of users selecting pilot $u$, or its multiplicity. The multiplicity
vector is $\boldsymbol m=[m_1,\ldots,m_U]$, with total user
count $K=\sum_{u=1}^{U}m_u$. The desired output is the unordered,
pilot-labeled set
$\mathcal X=\{(u_k,\phi_k,\theta_k,r_k)\}_{k=1}^{K}$.
The pilot labels identify transmitted sequences, not individual
devices sharing a pilot.

% The localization problem is to jointly infer the active pilots,
% their multiplicities, and the corresponding 3-D user locations
% from the received signal observation $\boldsymbol y$, the public pilot pool, known RIS states
% and tone offsets, and the estimated channel responses $\{\widehat{\boldsymbol H}_f\}$.
% The receiver must produce an estimate $\widehat{\mathcal X}$
% of the complete user set without knowing $K$ or the per-pilot
% multiplicities in advance. The empty set is a valid output
% when $K=0$.
Given the received signal observation $\boldsymbol y$, the public pilot pool, known RIS states and tone offsets, as well as the estimated channel responses $\{\widehat{\boldsymbol H}_f\}$, the objective of the localization problem is to jointly infer the active pilots,
their multiplicities, and the corresponding 3-D user locations. 
The receiver must reconstruct an estimate $\widehat{\mathcal X}$
of the complete user set without knowing $K$ or the per-pilot
multiplicities in advance. The empty set is a valid output
when $K=0$.

% Let $m_u=\sum_{k=1}^{K}\mathbf{1}\{u_k=u\}$ denote the number of
% users selecting the same pilot $u$,  also known as multiplicity.  The receiver has no prior knowledge of the active pilots, the
% multiplicity vector $\boldsymbol m=[m_1,\ldots,m_U]$, or the
% total user count $K=\sum_{u=1}^{U}m_u$.
% The desired output is the unordered pilot-labeled set
% $\mathcal X=\{(u_k,\phi_k,\theta_k,r_k)\}_{k=1}^{K}$.
% The pilot labels identify transmitted sequences, not individual devices
% sharing a pilot.  The receiver estimates $\widehat{\mathcal X}$ from
% $\boldsymbol y$, the public pilot pool, known RIS states and tone
% offsets, and $\{\widehat{\boldsymbol H}_f\}$.
% The empty set is a valid output for $K=0$. 

\section{Proposed RSSE Framework}
\label{sec:proposed_method}

The proposed RSSE framework consists of three stages:
physics-based candidate search, pilot-aware Transformer inference,
and joint location selection and refinement, as illustrated in
Fig.~\ref{fig:overview}.

\noindent\textbf{Physics-based candidate search.}
This search identifies candidate user locations by comparing the
received measurements with predicted signal responses over a
spatial grid. For pilot $u$, trial location $\boldsymbol q$, and
observation or residual $\boldsymbol e$, the matched-filter score is
\begin{equation}
s_u(\boldsymbol q;\boldsymbol e)
=\frac{|\boldsymbol b_u(\boldsymbol q)^H\boldsymbol e|^2}
{\max(d_{\rm ch},\epsilon)},
\quad
d_{\rm ch}=\frac{L}{N}\sum_{f=1}^{F}
\|\widehat{\boldsymbol H}_f\|_{\rm F}^{2},
\label{eq:evidence}
\end{equation}
where $\epsilon>0$ prevents division by zero. For RIS phases drawn
independently and uniformly from the available 3-bit phase states,
$d_{\rm ch}$ is the expected response energy for a fixed channel
estimate and sounding configuration. The exact response energy
for a realized RIS schedule generally depends on location.

For each pilot, the initial search evaluates the matched-filter scores
$s_u(\boldsymbol q;\boldsymbol y)$ over the coarse grid as configured in
Table~\ref{tab:setup}. High-scoring grid points provide candidate
locations, and non-maximum suppression (NMS) removes candidates
close in both angle and range. These are possible pilot--location
pairs, not detected users.

% For RIS phases drawn
% independently and uniformly from the 3-bit phase states,
% $d_{\rm ch}$ is the expected response energy under
% Eq.~\eqref{eq:spherical_response}. The search uses this common
% normalization, although the exact response energy for a realized
% RIS schedule generally depends on location. 

% The initial search uses
% $\boldsymbol e=\boldsymbol y$ on the coarse grid, describe in Table~\ref{tab:setup},
% for every pilot. Non-maximum suppression (NMS) is applied to remove candidates
% close in both angle and range. Retained candidates are possible
% pilot--location pairs, not detected users. \textcolor{blue}{(revise: The retained pairs represent potential pilot–location hypotheses rather than
% confirmed user detections.)}

\begin{table}[!b]
\vspace{-6mm}
\caption{System and search settings; tuples use $(\phi,\theta,r)$.}
\label{tab:setup}
\centering
\footnotesize
\setlength{\tabcolsep}{3pt}
\renewcommand{\arraystretch}{1.0}
\begin{tabularx}{\columnwidth}
{@{}>{\raggedright\arraybackslash}p{0.28\columnwidth}%
>{\raggedright\arraybackslash}X@{}}
\toprule
Parameter & Setting \\
\midrule
BS / RIS &
$8\times8$ / $16\times16$; spacing $\lambda/2$ \\
Carrier / bandwidth &
3.5~GHz / 100~MHz \\
Users / pilots &
$K=0$--$3$; $U=8$ fixed QPSK pilots; selection with replacement;
max. cross-correlation 0.031 ($64\times64$) \\
User region &
$\phi\in[-60^\circ,60^\circ]$,
$\theta\in[-30^\circ,30^\circ]$,
$r\in[1,10]$~m \\
RIS / calibration &
3-bit random states; 256-state LS at 20-dB pilot SNR \\
SNR / power &
Scene SNR $[-5,20]$~dB; user-power offsets $[-9,9]$~dB \\
Sounding $L\times F$ &
$32\times32$, $64\times64$ (default), $128\times128$ \\
Coarse search &
$61\times61\times19$; spacing $(2^\circ,1^\circ,0.5\,\mathrm m)$;
up to 16 candidates/pilot \\
NMS thresholds &
$(2^\circ,2^\circ,\max(0.25\,\mathrm m,0.1r))$ \\
Residual search &
3 rescans per pilot per angular spacing ($0.25^\circ$, $0.125^\circ$);
up to 32 candidates/rescan \\
\bottomrule
\end{tabularx}
\end{table}
To expose weaker users, we perform independent residual-search runs for
each pilot and each angular spacing as configured in Table~\ref{tab:setup}. Every run
starts from the highest-scoring initial candidate for that pilot and
$\boldsymbol e_{u,0}=\boldsymbol y$. At iteration $t$, the tentative
location is refined against the current residual within $\pm1^\circ$
in azimuth, $\pm0.5^\circ$ in elevation, and $\pm0.5$~m in range.
The run's angular spacing is used for both angles, with a range spacing
of 0.05~m. The refined location $\tilde{\boldsymbol q}_{u,t}$ maximizes
$s_u(\boldsymbol q;\boldsymbol e_{u,t})$ over this grid.
With $\boldsymbol b_{u,t}=\boldsymbol b_u(\tilde{\boldsymbol q}_{u,t})$,
an unregularized scalar least-squares (LS) fit estimates its gain, and its
reconstructed signal is subsequently subtracted:
\begin{equation}
\widehat\gamma_{u,t}
=\frac{\boldsymbol b_{u,t}^{H}\boldsymbol e_{u,t}}
{\max(\|\boldsymbol b_{u,t}\|_2^2,\epsilon)},
\quad
\boldsymbol e_{u,t+1}
=\boldsymbol e_{u,t}-\widehat\gamma_{u,t}\boldsymbol b_{u,t}.
\label{eq:residual_update}
\end{equation}

This scalar fit uses the exact response energy, and the gains of
previously canceled users remain fixed. We rescan the coarse
grid for the same pilot using the updated residual
$\boldsymbol e_{u,t+1}$. Candidates near previously canceled
locations are excluded before NMS, and the highest-scoring
remaining candidate becomes the next tentative location.
Each run performs three residual searches, with refinement and
cancellation before each. Initial and residual candidates are
then merged, removing duplicate pilot--location pairs. The combined
candidate pool is passed to the pilot-aware network.

\noindent\textbf{Pilot-aware Transformer network.}
The candidate pool may contain several plausible locations for one
user. To resolve these ambiguities, the pilot-aware network uses two Transformer modules: a candidate ranker
that filters the candidate pool and a candidate encoder that processes the
retained candidates jointly before per-pilot decoding.
Each candidate has an 18-dimensional feature vector.
Its log search score is standardized both across the
full candidate pool and among candidates sharing its pilot. The vector also includes its normalized rank in
the pool, whether it came from the initial or a residual
search, normalized $(\phi,\theta,\log r)$ coordinates,
an eight-dimensional one-hot pilot label, and three
features describing the sounding configuration. The candidate ranker is a four-layer
pre-normalization Transformer with width 128 and four attention
heads. It assigns retention scores to each candidate and retains up to 64 highest-scoring
candidates.

The retained candidates are then fed into a separate three-layer, four-head candidate encoder. The encoder incorporates retention scores standardized over the retained set, enabling joint reasoning across all remaining hypotheses. Following the encoder, a three-step recurrent attention decoder generates up to three source slots for each pilot, with each slot corresponding to one potential user. To exploit pilot information, the decoder restricts each slot's attention to candidates associated with the corresponding pilot label. It outputs both candidate-selection scores and a slot-existence score that indicates the likelihood of a user being present in that slot.
% It processes the retained features together with
% retention scores standardized over the retained set. A three-step
% recurrent attention decoder then forms up to three source slots per
% pilot, each representing one possible user. The decoder restricts
% each slot's attention to candidates with the corresponding pilot
% label. It produces candidate-selection scores and a slot-existence
% score indicating whether that user is present. 
A multiplicity head combines the pilot and slot representations with the slot-existence
scores to predict $p_u(m)$, the probability that pilot $u$ is used
by $m\in\{0,1,2,3\}$ users. A joint decision then enforces the
maximum of three active users:
\begin{equation}
\widehat{\boldsymbol m}
=\arg\max_{\boldsymbol m\in\mathcal M}
\sum_{u=1}^{U}\log p_u(m_u),
\qquad
\widehat K=\sum_u\widehat m_u,
\label{eq:map_count}
\end{equation}
where $\mathcal M=\{\boldsymbol m\in\{0,1,2,3\}^{U}:
\sum_u m_u\leq3\}$. Pilot $u$ is declared active when $\widehat m_u>0$.
An all-zero prediction returns the empty set without further location
selection.

\noindent\textbf{Joint location selection and refinement.}
The predicted multiplicities determine how many locations are
required for each pilot, but several candidate combinations may
remain plausible. For pilot $u$, the $\widehat m_u$ slots with
the highest slot-existence scores each contribute up to eight candidates
with the highest candidate-selection scores. Each hypothesis
$S\in\mathcal H$ assigns one same-pilot candidate to each selected
slot without reuse, so $|\mathcal H|\leq8^{\widehat K}\leq512$.
These hypotheses are evaluated against the original measurements
$\boldsymbol y$, not the search residuals.

We assess signal consistency by fitting gains on one measurement
partition and predicting the measurements in the other. The measurement indices are divided into two complementary sets, $\Omega_A = \{(l,f,a) : (l+f) \bmod 2 = 0\}$ and $\Omega_B = \Omega_A^c$, where $a$ indexes the base station antennas. Subscripts $A$ and $B$ denote quantities restricted to these respective partitions.
For a given hypothesis $S \in \mathcal{H}$ with response matrix $\boldsymbol{B}_S$, the joint complex gain vector estimated on partition $A$ is
\begin{equation}
\widehat{\boldsymbol{\alpha}}^{(A)}_S = \Big(\boldsymbol{B}_{S,A}^{H}\boldsymbol{B}_{S,A} + \lambda_{S,A}\boldsymbol{I}\Big)^{-1}\boldsymbol{B}_{S,A}^{H}\boldsymbol{y}_A,
\label{eq:joint_refit}
\end{equation}
where $\lambda_{S,A} = \rho \cdot \operatorname{tr}(\boldsymbol{B}_{S,A}^{H}\boldsymbol{B}_{S,A}) / |S|$ with regularization factor $\rho = 10^{-6}$. Estimating the gains from partition $B$ in the same way gives
$\widehat{\boldsymbol\alpha}^{(B)}_S$. The mean cross-partition
prediction error is
\begin{equation}
\begin{aligned}
M_{\rm cf}(S)
&=\frac{1}{|\Omega_A|+|\Omega_B|}\Big(
\|\boldsymbol y_B-\boldsymbol B_{S,B}
\widehat{\boldsymbol\alpha}^{(A)}_S\|_2^2\\
&\hspace{18mm}+
\|\boldsymbol y_A-\boldsymbol B_{S,A}
\widehat{\boldsymbol\alpha}^{(B)}_S\|_2^2\Big).
\end{aligned}
\label{eq:crossfit_score}
\end{equation}
This separates gain estimation from scoring, although candidate
generation uses the full observation.
Each hypothesis $S$ is evaluated on two complementary criteria:
(1) Candidate-Selection Score: $\pi(S) = \sum_{(u,s,j)\in S} a_{u,s,j}$, where $a_{u,s,j}$ is the neural decoder's score for assigning candidate $j$ to slot $s$ of pilot $u$, and (2) Signal-Consistency Score: $g(S) = -\log \max(M_{\rm cf}(S), \epsilon)$, derived from the cross-fitting error.
Both scores are standardized across all $S \in \mathcal{H}$ into zero-mean, unit-variance scores $z[\pi(S)]$ and $z[g(S)]$. 
%(If $|\mathcal{H}| = 1$ or a score's variance is numerically negligible, its standardized contribution is set to zero.) 
The combined score is
\begin{equation}
F(S) = z[\pi(S)] + z[g(S)].
\label{eq:fused_score}
\end{equation}

Let $S_F$ and $S_\pi$ denote the hypotheses maximizing $F(S)$ and $\pi(S)$ over $\mathcal{H}$, respectively. To guard against candidate sets with highly correlated signal responses, we compare the condition numbers of their regularized Gram matrices across the full observation and both measurement partitions. We select \(S_F\) unless its maximum condition number is nonfinite or exceeds twice that of \(S_\pi\), in which case we select \(S_\pi\).

Finally, we refine the selected locations by updating range, angles,
and range again. Range trials cover $[1,10]$~m at 0.25-m spacing;
angular trials span $\pm1.5^\circ$ in azimuth and $\pm1.25^\circ$
in elevation at $0.25^\circ$ spacing. At each trial, we jointly refit
all selected user gains and evaluate the regularized fitting error
\begin{equation}
J(S)=\min_{\boldsymbol\alpha}\left\{
\|\boldsymbol y-\boldsymbol B_S\boldsymbol\alpha\|_2^2
+\lambda_S\|\boldsymbol\alpha\|_2^2\right\},
\label{eq:refinement_objective}
\end{equation}
where $\lambda_S=10^{-4}\operatorname{tr}(\boldsymbol B_S^H
\boldsymbol B_S)/|S|$ is recomputed for each trial. An update is
accepted only if it reduces $J(S)$ by more than $10^{-6}$ of its
current value. 
Joint selection and refinement preserve the inferred multiplicities
$\widehat{\boldsymbol m}$ and total user count $\widehat K$.

\section{Simulation Setup}
\label{sec:experiments}

\begin{table*}[!t]
%\vspace{-5mm}
\centering
\caption{Comparison of user counting, localization, and computation time with
64 RIS states and 64 frequency tones.}
\label{tab:baselines}
\footnotesize
\begin{tabular*}{\textwidth}{@{\extracolsep{\fill}}lrrrrrr@{}}
\hline
Method & \shortstack{User-count\\accuracy (\%)} & \shortstack{Complete-set\\success (\%)} & F1 & OSPA (m) & \shortstack{Known-$K$\\success (\%)} & \shortstack{Mean/p95\\time (s)} \\
\hline
MF/GLRT & 56.6 & 31.9 & 0.582 & 0.768 & 36.9 & 0.180/0.184 \\
NOMP/RELAX & 73.6 & 62.1 & 0.862 & 0.403 & 84.0 & 0.776/0.804 \\
Group-FISTA & 76.0 & 67.8 & 0.889 & 0.359 & 88.5 & 1.711/2.134 \\
3-D MUSIC & 30.5 & 22.8 & 0.468 & 1.308 & 36.3 & 0.718/1.781$^\dagger$ \\
Modified MUSIC & 21.4 & 12.3 & 0.135 & 1.673 & 17.1 & 0.428/0.443 \\
NF-SubspaceNet & 60.1 & 21.2 & 0.380 & 1.131 & 25.9 & 0.126/0.156 \\
DCD-MUSIC & 57.2 & 16.1 & 0.141 & 1.190 & 17.6 & 0.112/0.129 \\
RSSE (physics-only) & 76.0 & 73.3 & 0.929 & 0.371 & 95.2 & 1.629/1.662 \\
\textbf{RSSE} & \textbf{95.6} & \textbf{93.9} & \textbf{0.979} & \textbf{0.119} & \textbf{96.7} & \textbf{0.270/0.294} \\
\hline
\end{tabular*}
\par\smallskip
\begin{minipage}{\textwidth}
Known-$K$ supplies only the total user count; pilot labels,
multiplicities, and locations remain estimated. 
p95 denotes the 95th percentile. Times exclude sounding and calibration.
$^\dagger$3-D MUSIC uses a Gram-matrix implementation timed on
1,024 scenes. A separate full-covariance benchmark took
37.415/38.454~s.
\end{minipage}
\vspace{-5mm}
\end{table*}

\noindent\textbf{Data configuration.}
BS--RIS channels are generated using the 3GPP TR~38.901
clustered delay-line model \cite{3gpp38901} implemented in NVIDIA Sionna \cite{hoydis2022sionna},
with Indoor Office-based scaling.
% Base station to RIS channels are generated using NVIDIA Sionna \cite{hoydis2022sionna} under the 3GPP TR~38.901 Indoor Office model \cite{3gpp38901}, with settings detailed in Table~\ref{tab:setup}. 
User locations are initially sampled independently and uniformly
in azimuth, elevation, and range, without minimum separation.
For nonempty scenes, SNR is the clean received power averaged over
the generated $128\times128$ grid and BS antennas, relative to
fixed noise power. Smaller configurations use subsets without
rescaling. Calibration uses LS with 256 quantized 2-D DFT states
and assumes known incident signals at the RIS elements.

We use 150,000 training scenes and separate 20,000-scene sets
for checkpoint selection, threshold tuning, and testing, with
disjoint BS--RIS channel realizations across all four sets.
Training and testing use the same mixture: 50\% natural access,
with $K$ uniform on $\{0,1,2,3\}$ and independent pilot selection;
25\% with a same-pilot pair among two or three users; and 25\%
with three users sharing one pilot. The forced-collision subsets
include selected weak-user and large-power-gap cases.

\noindent\textbf{Evaluation criteria.}
The complete-set success rate is the fraction of scenes with the
correct user count and a one-to-one, same-pilot match for every
user within $1^\circ$ azimuth, $0.5^\circ$ elevation, and
$\max(0.25\,\mathrm{m},0.1r_k)$ range error, where $r_k$ is the true
range. Matching uses pilot-aware Hungarian assignment; empty scenes
require empty outputs. We also report user-count accuracy, user-level
F1 from matched, missed, and extra users pooled across scenes, and
pilot-aware Cartesian optimal subpattern assignment (OSPA) distance
with cutoff $c=2$~m and order $p=2$~\cite{schuhmacher2008ospa}.
Pilot mismatches incur the OSPA cutoff.

\noindent\textbf{Training protocol.}
A candidate is labeled positive if its trial grid contains a
location matching a same-pilot user within the evaluation tolerances.
The grid spans a local angular neighborhood and the full range
interval $[1,10]$~m. We first train the candidate ranker. With
the ranker fixed, the encoder and decoder learn candidate selection
and user presence through one-to-one same-pilot matching. The
multiplicity head is trained last, with the preceding modules fixed,
to estimate the number of users per pilot. The same trained models
are used for all sounding configurations.

\noindent\textbf{Baselines.}
We benchmark RSSE against model-based and learned baselines: MF/GLRT, pilot-aware NOMP/RELAX \cite{mamandipoor2016nomp,li1996relax}, Group-FISTA \cite{beck2009fista}, 3-D MUSIC \cite{schmidt1986music}, adapted Modified MUSIC \cite{ramezani2024modifiedmusic}, NF-SubspaceNet, and DCD-MUSIC \cite{gast2026aisubspace}. All methods use the same measurements, pilots, RIS states,
tone offsets, and channel estimates, with $K\leq3$ but no
supplied count in the main comparison. Subspace methods
use per-pilot regularized-LS reconstructions. 3-D MUSIC
uses noise whitening, while Modified MUSIC applies per-tone
spatial smoothing and range-based alias resolution.
NF-SubspaceNet and DCD-MUSIC are adapted to the planar
wideband setting with separately trained multiplicity heads;
neither receives RSSE candidates or features. Their reported
metrics are averaged over three independently trained models.
Model-based count-selection rules are fixed before testing. RSSE (physics-only) retains the same candidate search and
location refinement but uses beam search to select the user
set. It jointly estimates user gains and chooses the count
by balancing measurement fit against a penalty for additional
users. 

\section{Results and Discussions}
\label{sec:results}

\noindent\textbf{Joint user counting and localization.}
Table~\ref{tab:baselines} compares RSSE against both model-based and learned localization baselines. Overall, RSSE achieves a 93.9\% complete-set success rate,
substantially outperforming Group-FISTA at 67.8\%. RSSE's higher user-level $F_1$ score and lower OSPA distance further confirm superior individual-user recovery and smaller overall spatial set error.

Under natural access, RSSE achieves 95.7\% complete-set success,
compared with 67.8\% for Group-FISTA. RSSE retains 94.8\% when
empty scenes are excluded. In challenging three-user forced same-pilot collision scenes, RSSE maintains a 91.2\% success rate, whereas Group-FISTA achieves 74.4\%. Thus, RSSE preserves its performance advantage across both natural access and deliberate collision scenarios.

Providing only the true total user count $K$ improves success rates to 96.7\% for RSSE and 88.5\% for Group-FISTA. Notably, Group-FISTA with true count knowledge still performs below RSSE operating without it. Finally, when evaluating under strict spatial tolerances (halving all angular and range thresholds), RSSE retains an 88.9\% success rate, outperforming its physics-only variant (72.0\%).

% Supplying only the true total count raises success to 88.5\%
% for Group-FISTA and 96.7\% for RSSE. Even with that information,
% Group-FISTA remains below RSSE without it.

% With all angular and range tolerances halved, RSSE still achieves
% 88.9\% complete-set success, compared with 72.0\% for its
% physics-only variant.

\begin{figure}[tb]
%\vspace{-3mm}
    \centering
    \includegraphics[width=\columnwidth]
    {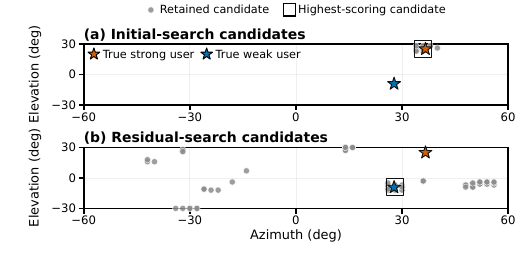}
    \caption{Angular projections of initial (a) and residual (b)
    candidates for two same-pilot users under a 30-dB received-power gap.
    Candidates are not final location estimates.}
    \label{fig:masking}
    \vspace{-3mm}
\end{figure}

\noindent\textbf{Ablation studies.}
We evaluate candidate generation, learned set inference, and final hypothesis selection on the 20,000-scene test set without retraining or parameter retuning.
Within each shared-pilot group, users with lower received power relative to the strongest user are categorized as weak users. Weak-user candidate-region recall is defined as the fraction of these users covered before learned ranking, using the trial-grid matching criterion (Section~\ref{sec:experiments}) to maximize coverage. Fig.~\ref{fig:masking} illustrates how signal cancellation uncovers candidates near weaker users. Incorporating residual search increases this recall from 17.3\% to 97.3\%, even without pre-cancellation grid refinement. This demonstrates that residual search successfully recovers candidate regions for the vast majority of weak users missed during initial search.

When residual search is active in both variants, incorporating pre-cancellation refinement increases the complete-set success rate from 86.5\% to 93.9\%—a 7.40 percentage-point gain (paired 95\% confidence interval (CI): [7.00, 7.82]). More accurate cancellation of stronger signals helps recover
weaker users, demonstrating that high candidate-region recall
alone does not ensure complete-set recovery.

Replacing the physics-only user-count decision with RSSE's predicted total count boosts success from 73.3\% to 92.2\%, indicating that learned count estimation accounts for most of the gain over the physics-only variant. Deploying full RSSE with these same predicted total counts yields an additional 1.66 percentage-point increase to 93.9\% (paired 95\% CI: [1.39, 1.93]). In challenging three-user same-pilot scenes, this gain widens to 3.30 percentage points, demonstrating that the full architecture provides substantial benefits beyond mere user-count estimation. 

Finally, combining the signal-consistency score and conditioning safeguard with candidate-selection scores yields a 0.57 percentage-point improvement over candidate-selection scores alone (paired 95\% CI: [0.455, 0.685]), while holding candidate combinations, predicted multiplicities, and refinement procedures fixed. Because using the signal-consistency score in isolation degrades performance, it serves as a complementary refinement to learned selection rather than a standalone replacement.

\begin{figure}[tb]
    \centering
    \includegraphics[width=\columnwidth]
    {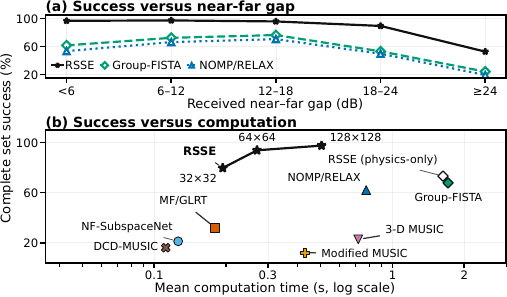}
    \caption{Complete-set success rate versus (a) received near--far gap and (b) mean processing time. Baselines use $64\times64$ sounding; RSSE is shown for three configurations. }
    \label{fig:overall}
\end{figure}

\noindent\textbf{Power imbalance and model mismatch.}
RSSE also demonstrates strong robustness in severe near--far scenarios, as illustrated in Fig.~\ref{fig:overall}(a). For scenes with at least two users, the received near--far gap is the difference (in dB) between the largest and smallest per-user mean received powers, each averaged over the full generated sounding grid. RSSE maintains a complete-set success rate above 95\% for near--far gaps below 18~dB. Even under extreme power disparities of 24~dB or greater, RSSE successfully recovers the complete user set in 52.8\% of scenes—more than double Group-FISTA's 24.4\% success rate.

Without retraining, RSSE exhibits 88.1--91.4\% success under the
moderate impairments in Table~\ref{tab:mismatch}, compared with
95.0\% nominally. These include timing offsets and phase drift
that the receiver does not estimate. Element-dependent amplitudes
have negligible effect on a separate paired panel, supporting the
equal-amplitude approximation for the evaluated single-path scenes.
% Larger calibration and RIS phase errors cause sharper losses,
% so accurate channel estimates and phase control remain important.
However, larger calibration and RIS phase errors result in sharper performance degradation, indicating that accurate channel estimation and precise phase control are critical for maintaining high localization performance.

\begin{table}[t]
\caption{Complete-set success rate (\%) under model mismatch.}
\label{tab:mismatch}
\centering
\footnotesize
\setlength{\tabcolsep}{2.5pt}
\renewcommand{\arraystretch}{1.02}
\begin{tabularx}{\columnwidth}
{@{}>{\raggedright\arraybackslash}Xcccc@{}}
\toprule
\multirow{2}{*}{Impairment}
& \multicolumn{2}{c}{Moderate mismatch}
& \multicolumn{2}{c}{Higher mismatch} \\
\cmidrule(lr){2-3}\cmidrule(l){4-5}
& Level & Success & Level & Success \\
\midrule
BS--RIS calibration SNR (dB)
& 10 & 91.4 & 5 & 64.2 \\
RIS phase error (RMS, deg)
& 10 & 88.1 & 20 & 54.4 \\
User timing offset (equiv. path, m)
& $\pm0.30$ & 90.5 & $\pm0.50$ & 76.7 \\
User phase drift (bound $\Delta$, deg)
& 45 & 89.3 & 90 & 74.2 \\
\midrule
User--RIS amplitudes$^\dagger$ &
\multicolumn{4}{c}{Equal: 93.5; $1/d_n$: 93.1} \\
\bottomrule
\end{tabularx}
\par\smallskip
\footnotesize\raggedright
The first four rows use 768 paired scenes reweighted to the test
mixture (nominal: 95.0\%). The total linear phase drift is bounded
by $\pm\Delta$. $^\dagger$The amplitude test uses a separate
2,048-scene panel; both aperture responses have unit norm.
\par
\vspace{-3mm}
\end{table}

\noindent\textbf{Sounding and computation.}
Fig.~\ref{fig:overall}(b) shows that RSSE achieves higher
complete-set success than NOMP/RELAX and Group-FISTA with
less computation. At $64\times64$, RSSE averages 0.270~s
per scene, compared with 1.629~s for its physics-only
variant. Candidate ranking and per-pilot count estimation
reduce the combinations that must be evaluated against
the received measurements. Timings include device transfers
but exclude sounding and calibration.

Increasing both RIS states and tones from 64 to 128
raises success to 97.6\% (a 3.74-percentage-point gain)
but quadruples the number of sounding resource elements. Reducing both dimensions to 32 drops success to 79.7\%. Thus, $64\times64$ represents a practical compromise between performance and resource overhead.

% Increasing both RIS states and tones from 64 to 128 raises success
% to 97.6\%, a 3.74-percentage-point gain, but requires four times
% the sounding resources. Reducing both to 32 lowers success to
% 79.7\%. Since power per resource element is fixed, larger
% configurations also use more sounding energy. Among the tested
% settings, $64\times64$ offers a useful balance between complete-set
% success and sounding resources.

\section{Conclusion}
\label{sec:conclusion}

We have proposed RSSE to recover complete user sets directly from superimposed signals in RIS-assisted near-field uplink communications, without a priori knowledge of the user count or explicit signal separation. RSSE achieves a 93.9\% complete-set recovery rate across the evaluated scenes, significantly outperforming Group-FISTA, which achieves 67.8\%. The learned user-count inference module accounts for most of the improvement over the physics-only variant, while the full RSSE framework delivers additional gains in complete-set recovery. Performance remains challenged by severe power imbalance and substantial model mismatches. Future work will extend RSSE to asynchronous user scenarios, larger user populations, adaptive sounding strategies, and experimental hardware validation.

\bibliographystyle{IEEEtran}

\bibliography{reference}

\end{document}